\documentclass[conference]{IEEEtran}
\IEEEoverridecommandlockouts
\usepackage{xcolor}
\usepackage{soul}
\usepackage[T1]{fontenc}
\usepackage{amsmath,amssymb}
\usepackage{booktabs}
\usepackage{graphicx}
\usepackage{tikz}
\usepackage{dsfont}
\usetikzlibrary{arrows.meta,positioning}
\usepackage{cite}
\usepackage{soul}
\usepackage[hidelinks]{hyperref}
\usepackage{multirow}

\tikzset{
  blk/.style     ={draw, rounded corners=2pt, align=center, inner sep=2pt,
                   font=\scriptsize, minimum height=6mm, minimum width=13mm},
  learned/.style ={blk, very thick},
  sig/.style     ={-{Stealth[length=1.6mm]}},
}

\begin{document}

\title{BeamCast: Learning a Beam-Space World Model for Predictive mmWave Beam Management}

\author{
\IEEEauthorblockN{Alireza Mohammadhosseini\IEEEauthorrefmark{1},
Md Raihan Uddin\IEEEauthorrefmark{1},
Mehdi Bennis\IEEEauthorrefmark{2},
Fatemeh Afghah\IEEEauthorrefmark{1}
\thanks{This material is based upon work supported by the National Science
Foundation under Grant Numbers CNS-2202972, CNS-2318726, and CNS-2232048.}}
\IEEEauthorblockA{
\textit{\IEEEauthorrefmark{1}Department of Electrical and Computer Engineering,
Clemson University, Clemson, SC, USA} \\
\textit{\IEEEauthorrefmark{2}Centre for Wireless Communications,
University of Oulu, Oulu, Finland}}%
}

\maketitle
\begin{abstract}
Millimeter-wave beam management is inherently partially observed: narrow directional beams must be realigned as users move, yet acquiring complete beam measurements consumes airtime that could otherwise carry data. When measurements are skipped, the base station must reason about how the unobserved beam state has evolved and when acquiring a new observation is worth its cost. We introduce \emph{BeamCast}, a beam-space world model that maintains a latent belief of the radio environment under intermittent channel observations. The model explicitly separates motion-driven state evolution from measurement-driven belief correction: continuously available user kinematics advance the latent state between measurements, while occasional beam sweeps update that state when new channel information becomes available. Multi-horizon training enables the learned belief to be rolled forward across unobserved slots and decoded into future beam-power profiles. Rather than training a separate predictive model for each decision, we freeze this world-model backbone and reuse its belief and rollouts for beam selection, selective probing, decision-delay compensation, and risk-aware user sounding under a shared measurement budget. Evaluated on 28 GHz ray-traced urban deployments including strict zero-shot transfer to entirely unseen cities, our approach reduces beam regret by 18.9\% compared to the baselines. Furthermore, relative to round robin scheduling, our adaptive scheduling cuts measurement overhead by 26.5\% and achieves a mean per-episode effective rate improvement of 4.98\% across all test episodes. These results demonstrate how a learned predictive state can jointly support communication decisions and observation acquisition under limited channel measurements.
\end{abstract}

\section{Introduction}

Sixth-generation (6G) wireless networks are expected to exploit millimeter-wave (mmWave) bands, where large bandwidths are available but propagation loss is
severe. Communication at these frequencies relies on narrow beams that concentrate transmission energy and must be adjusted as users move. The base station identifies suitable beams by sweeping a codebook, with each probe symbol reducing the resources available for data transmission. When several mobile users share a frame, the measurement budget may not support frequent updates for every user. Beam management therefore extends beyond initial access to a sequential resource allocation problem: selecting the serving beam for each user and determining which users to measure next.

Both decisions depend on differences in channel evolution across users. A
vehicle on a straight street may retain the same beam for an extended period,
whereas one turning a corner may experience an abrupt change in the preferred
beam. Reducing the measurement scope introduces a further trade-off: probing
only a subset of the codebook preserves airtime but provides less complete
channel information.

Existing beam-prediction methods are primarily designed to infer the next serving beam or channel state from a recent observation history~\cite{lim2021tracking,liu2026beamworld}. This formulation is insufficient when channel measurements themselves are costly and acquired intermittently. Once a user is not sounded, the predictor must propagate its estimate through an observation gap whose duration depends on the measurement policy; when a new sweep becomes available, that estimate must be corrected using the observation. Moreover, beam management requires more than predicting the strongest beam. The same predicted state should support decisions about which codebook entries to probe, which users require a fresh measurement, and how a beam will evolve during control latency. These decisions are coupled because sounding changes what the base station observes, but not how the underlying radio environment evolves. A model trained only for one-step beam prediction therefore does not provide an explicit predictive state that can be advanced, corrected, and reused across such decisions. This motivates a world-model formulation of beam management. Rather than mapping a fixed window of observations directly to a beam decision, a world model maintains a persistent latent belief of beam-space state. User motion advances this belief when channel measurements are unavailable, while newly acquired beam measurements correct it when sounding occurs. The resulting latent state can be rolled forward over multiple unobserved slots and queried by downstream  heads~\cite{chen2026wwm}.

\begin{figure}[t]
    \centering
    \includegraphics[width=0.9\linewidth]{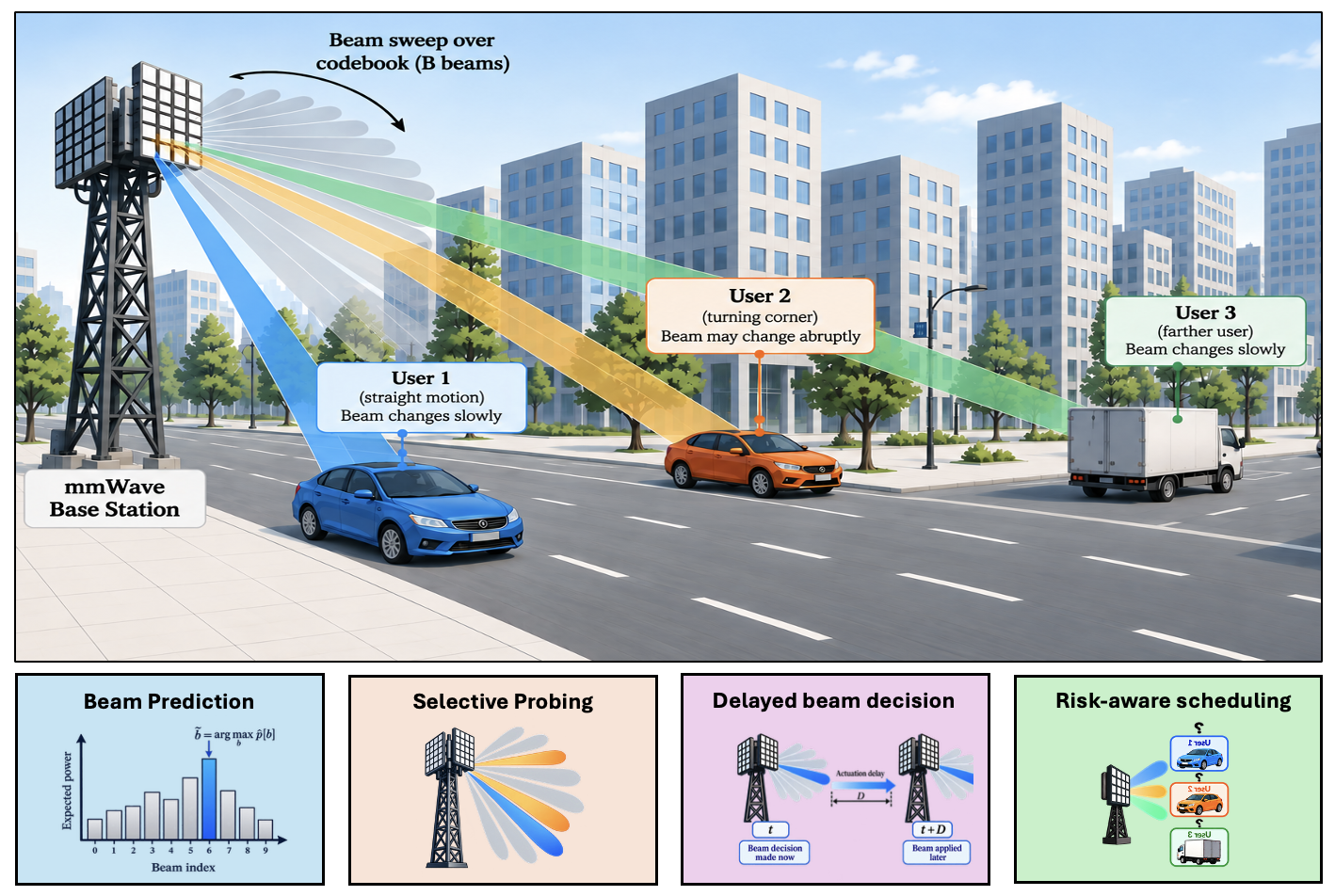}
    \vspace{-2mm}
    \caption{BeamCast and its applications. A single
    frozen belief supports distinct beam-management tasks.}
    \label{fig:app}
    \vspace{-5mm}
\end{figure}

We therefore formulate beam management as a partially observed sequential decision problem. We propose \emph{BeamCast}, a task-oriented beam-space world model under partial observation that maintain a predictive belief over beam-space dynamics. The belief is advanced using continuously observed user motion when channel measurements are unavailable and corrected whenever a new beam measurement is acquired. 
The recurrent transition advances the belief and a shared multi-horizon decoder predicts beam-profile shifts across unobserved slots. The backbone is then frozen, and its predictions are reused across serving-beam selection, selective probing, delay compensation, and risk-aware user sounding (Fig.~\ref{fig:app}). Our contributions are:

\begin{itemize}
\item A motion-conditioned beam-space world model that  is trained with multi-horizon beam-alignment supervision to remain predictive across missing observations.

\item A unified use of the frozen belief for distinct  beam-management tasks: selective beam probing, delayed beam decisions, and risk-aware user sounding under a shared measurement budget.

\item A system-level evaluation that accounts for the airtime cost of acquiring channel observations, rather than evaluating prediction accuracy alone, including zero-shot transfer to entirely unseen ray-traced cities.
\end{itemize}

\section{Related Work}
%\fa{having a hard-time with stroy being told here. in first paragraph, we want to say the limitation with current ML-based methods is not that they are bad predictors, the problem is  that they are generally trained around a specific prediction and do not define a reusable predictive state that is usable through variable measurement gaps and reused for measurement acquisition. In the second paragraph, we can move to foundation and world models. we need to make the case how learning a representation space for multiple downstream task is different from what world model does (coupled problem of beam-state evolution + selective observation acquisition + airtime cost) }
Learning-based beam tracking and management methods use temporal and sensing information to predict the serving beam. In~\cite{jay2024bm}, the authors evaluate AI/ML models for spatial-domain prediction of the best beam from a measured subset of the codebook and for time-domain prediction of future beams from past reports. An LSTM-based channel predictor~\cite{lim2021tracking}
forecasts path angles from channel estimates and inertial signals for Bayesian tracking and adaptive sounding-beam design, and BeamWorld~\cite{liu2026beamworld}
forecasts vehicle trajectories and visual features to refine a geometry-based angle estimate for vehicle-to-vehicle beam prediction. \cite{michelusi2018sweeping} jointly optimize beam sweeping and data communication under a vehicular mobility model. These studies emphasize specific beam prediction, tracking and measurement
optimization tasks, rather than learning a predictive state that supports multiple beam-management decisions across varying measurement gaps and the selection of future measurements.

World models connect learned environment representations with
prediction and decision-making~\cite{hafner2023dreamerv3, zhao2025cognitive}. In wireless systems, this line of work
has formed around predictive representation learning, through latent
dynamics models and masked-signal pretraining~\cite{alikhani2024lwm}, with the frozen pretrained backbone later adapted to new downstream tasks~\cite{mdraihan2026}. In~\cite{bouchaaya2024latent}, the
authors use a joint-embedding predictive architecture (JEPA)~\cite{jepa} to predict channel state information (CSI) embeddings conditioned on user velocity.
LatentWave~\cite{mohamed2026latentwave} predicts masked CSI and spectrogram
regions in latent space and evaluates the learned representations on tasks
including beam prediction. Chen et al.~\cite{chen2026wwm} combine CSI, point clouds and user trajectories in a multimodal JEPA and reuse a frozen backbone with trained heads for several communication tasks. However, reusing a representation across tasks does not by itself establish how a predictive state should evolve between measurements or guide the acquisition of new observations.

In contrast to prior beam predictors and wireless representation learning models, our objective is not only to forecast the serving beam, but to learn a persistent predictive state that remains useful when channel observations are skipped and that supports both communication decisions and the acquisition of future measurements. \textit{BeamCast} achieves this by learning motion-driven latent dynamics and measurement-driven belief updates, then reusing the frozen belief for beam selection, selective probing, delay compensation, and risk-aware sounding under an explicit airtime budget.

\section{System Model}
\label{sec:model}

A base station (BS) with $N_a$ antennas serves $N$ single-antenna mobile users in slots of duration $T_s$. Let $\mathbf h_{u,t}\in\mathbb C^{N_a}$ denote the channel of user $u$ in slot $t$ and $\{\mathbf w_b\}_{b=0}^{B-1}$, $\mathbf w_b\in\mathbb C^{N_a}$, a DFT codebook of $B$ beams. Each user also reports its position every slot, from which the BS forms a kinematic feature vector $\mathbf m_{u,t}\in\mathbb R^{9}$. At each slot, the BS transmits data using one beam to each user and may sweep at most $M$ of the users at a cost of $B$ probe symbols each. Throughout, a \emph{probe} is one beam measured on one user and is the unit of measurement cost, a \emph{sweep} is a full $B$-beam probe of one user and \emph{sounding} is the decision of which users to measure in a slot; \emph{measurement} refers to any of these where the distinction does not matter. The sounded set is $\mathcal{A}_t$, with $|\mathcal A_t|\le M$, and $\rho_t$ is the fraction of the slot its probes consume. The \emph{controller} selects $\mathcal A_t$ and the serving beam $\tilde b_{u,t}$ of each user based on a \emph{policy}. Sounding more users can improve the served beam while leaving less of the slot for data.

The sounding action gates the observation and not the reality or state of the system:
\begin{equation}
  \Pr\bigl(\mathbf{h}_{u,t+1} \mid \mathbf{h}_{u,t}, \mathcal{A}_t\bigr)
  = \Pr\bigl(\mathbf{h}_{u,t+1} \mid \mathbf{h}_{u,t}\bigr),
  \label{eq:gate}
\end{equation}
%\fa{need a more clear explanation} \red{since measuring a user changes what the base station knows and nothing about where the user goes. This motivates maintaining a state summarizing the observation history. Recorded channel trajectories can be replayed under different policies by recomputing their observations, beliefs, beams and overhead. Replay is exact within the trajectory and observation model.}
Measuring a user changes only the information available at the BS and does not affect the user's motion or the underlying channel evolution. Therefore, if a user is not sounded, its channel continues to evolve while the BS must rely on its previously acquired measurements and motion information. This motivates maintaining a belief state that summarizes the available observation history. Because the recorded user trajectories and channel sequences are fixed, the same episode can be evaluated under different sounding decisions simply by revealing different channel measurements and recomputing the resulting belief states, serving beams, and measurement overhead.

For user $u$, the beam-space power profile and its dB form are
$p_{u,t}[b]=|\mathbf{h}_{u,t}^{\mathsf H}\mathbf{w}_b|^2$ and
$\mathbf{y}_{u,t}[b]=10\log_{10}p_{u,t}[b]$. The profile is what a sweep returns
and the only channel quantity the model observes. The \emph{held profile} $\mathbf y^{\mathrm{hold}}_{u,t}$, with linear form $\mathbf p^{\mathrm{hold}}_{u,t}$, keeps the most recent measured value of each beam. Prediction quality is measured by beam regret, the dB loss from serving $\tilde b_{u,t}$ instead of the best beam $b^\star_{u,t}=\arg\max_b\mathbf y_{u,t}[b]$:
\begin{equation}
  \Delta_{u,t} = \mathbf{y}_{u,t}[b^\star_{u,t}]
               - \mathbf{y}_{u,t}[\tilde b_{u,t}],
  \label{eq:regret}
\end{equation}
with both terms evaluated on the same realized profile so that selection loss is not mixed with channel variation. System results use equal-power simultaneous streams with interference treated as noise:
\begin{equation}
 R_{u,t}=\log_2\!\left(1+
 \frac{P_s p_{u,t}[\tilde b_{u,t}]}
 {\sigma^2+P_s\sum_{v\ne u}p_{u,t}[\tilde b_{v,t}]}\right),
 \label{eq:rate}
\end{equation}
where power is $P_s=1/N$ and $\sigma^2$ is noise power. Effective sum spectral efficiency is
$(1-\rho_t)\sum_uR_{u,t}$ in bit/s/Hz, with
$\rho_t=B|\mathcal A_t|/N_{\mathrm{sym}}$ for full sweeps and
$\rho_t=K|\mathcal A_t|/N_{\mathrm{sym}}$ 
for probing $K$ beams per sounded user.
Here, $N_{\mathrm{sym}}$ counts the probe-equivalent symbols available in a
decision slot.

\section{BeamCast: Beam-Space World Model}
\label{sec:wm}
%\fa{$\mathcal{T}$ not defined}
%\fa{$\gamma$ and K* not defined}
%\fa{m not defined, please check this section carefully and make sure all parameters and notations are defined the first time you refer to them, also mention the dmensions}

We learn BeamCast, a world model of the beam-space under partial observation.
The latent state summarizes a user's measured profiles and kinematic history. 
%We use the term world model in the task-oriented sense: the latent is a belief of the radio environment that can be advanced under observed motion without new channel measurements, while acquired observations correct it. Repeated application of the transition and decoder produces a rollout without additional channel measurements. The Multi-horizon training prepares the frozen backbone for the beam-management tasks in Section~\ref{sec:exp}.
%BeamCast maintains, for each user, a latent belief about the beam-space state, summarizing the user's measured profiles and kinematic history. 
Between channel measurements, the observed motion advances this belief; when a new measurement is acquired, it corrects the belief. Repeatedly applying the transition and decoder rolls the belief forward over unobserved slots, and multi-horizon training keeps this rollout predictive. We call BeamCast a world model in this task-oriented sense: it predicts how beam-space state evolves under motion and measurement rather than modelling the full radio environment, and its frozen backbone serves the beam-management tasks in Section~\ref{sec:exp}.
\begin{figure}[t]
\centering
\includegraphics[width=0.9\linewidth]{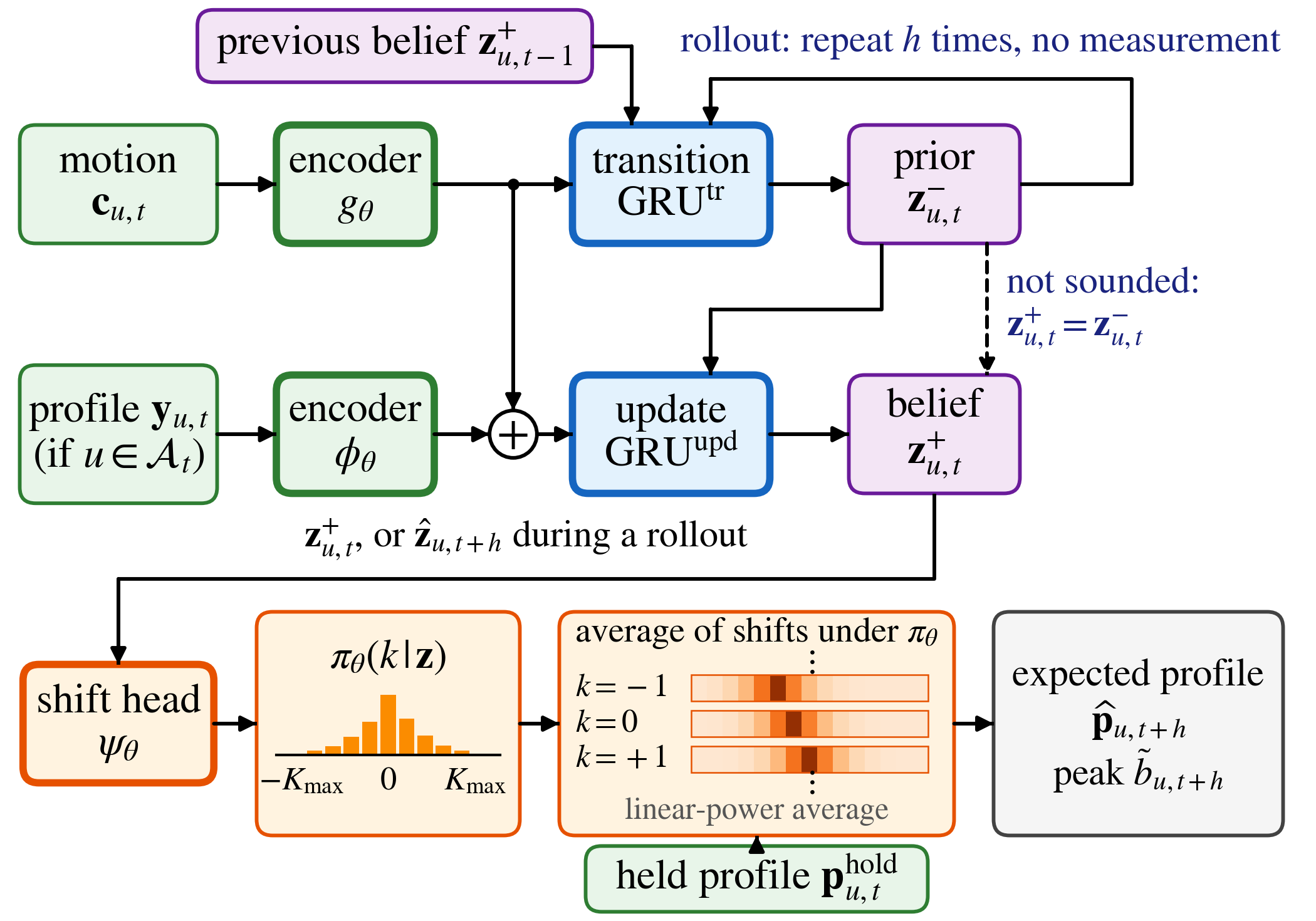}
\caption{BeamCast components. The transition unit advances the state on
motion; the update unit folds in a sweep when one arrives. The
shift head is shared across horizons and decodes a translation of the
profile.}
\label{fig:blocks}
\vspace{-5mm}
\end{figure}

Each user carries a latent state $\mathbf z_{u,t}\in\mathbb R^{d}$ where $d$ is the state width, and the parameters $\theta$ of all learned components are shared across users. The conditioning vector $\mathbf c_{u,t}=\bar{\mathbf m}_{u,t}\in\mathbb R^{9}$ is the kinematic feature vector $\mathbf m_{u,t}$ introduced in  Sec.~\ref{sec:model}, normalized per feature. It contains two-dimensional position, velocity and acceleration, distance to the base station, and the sine and cosine of the bearing. Motion enters as an exogenous input that the controller does not select; the sounding action determines whether a channel observation is supplied to the update unit.

Two gated recurrent units act on a common state in sequence
(Fig.~\ref{fig:blocks}). Every slot the transition unit forms the prior from the
previous posterior:
\begin{equation}
  \mathbf{z}^-_{u,t}=\mathrm{GRU}^{\mathrm{tr}}
  \bigl(g_\theta(\mathbf{c}_{u,t}),\,\mathbf{z}^+_{u,t-1}\bigr),
  \label{eq:prior}
\end{equation}
and when a sweep arrives the update unit folds it in:
\begin{equation}
  \mathbf{z}^+_{u,t}=\mathrm{GRU}^{\mathrm{upd}}
  \bigl(\phi_\theta(\mathbf{y}_{u,t})+g_\theta(\mathbf{c}_{u,t}),\,
  \mathbf{z}^-_{u,t}\bigr),
  \label{eq:post}
\end{equation}
with $\mathbf{z}^+=\mathbf{z}^-$ otherwise. Here $g_\theta:\mathbb R^{9}\to\mathbb R^{d}$ and $\phi_\theta:\mathbb R^{B}\to\mathbb R^{d}$ are the motion and profile encoders, and $\mathrm{GRU}(\mathbf x,\mathbf z)$ denotes a gated recurrent unit with input $\mathbf x$ and hidden state $\mathbf z$. We call $\mathbf{z}^+$ the
\emph{belief} and $\mathbf{z}^-$ its prior. Iterating \eqref{eq:prior} alone from $\hat{\mathbf z}_{u,t}=\mathbf z^+_{u,t}$ gives the rollout $\hat{\mathbf z}_{u,t+h}$, $h=1,2,\dots$: it consumes no observation and can be run to any depth. The profile
encoder $\phi_\theta$ divides the $B$-dimensional profile into contiguous patches of eight beams and maps each through a shared network, which preserves local beam-space structure.

Absolute profiles depend on deployment geometry, motivating a constrained
prediction target whose transfer can be evaluated across cities. Therefore,
the shift head $\psi_\theta$ maps the state to a categorical distribution $\pi_\theta(k\mid\mathbf{z})=\mathrm{softmax}(\psi_\theta(\mathbf z))_k$ over
integer circular translations $|k|\le K_{\max}$ of the held profile
$\mathbf{y}^{\mathrm{hold}}_{u,t}$, which under full-sweep operation is replaced by a complete measurement and the served beam is the peak of the expected power:
\begin{equation}
  \widehat p_{u,t+h}[b]=\sum_k \pi_\theta\bigl(k\mid\hat{\mathbf{z}}_{u,t+h}\bigr)\,
  \mathcal{T}_k\bigl(\mathbf{p}^{\mathrm{hold}}_{u,t}\bigr)[b],
  \label{eq:decode}
\end{equation}
where $\mathcal T_k(\mathbf p)[b]=p[(b-k)\bmod B]$ circularly shifts a profile by $k$ beams, with $\tilde b_{u,t+h}=\arg\max_b\widehat p_{u,t+h}[b]$. Averaging in linear power gives an expected-power decision under the predicted translation
distribution.

Training rolls the state $H$ steps from every slot with no measurement
re-injected, applying the shared head at each step and minimizes: 
\begin{equation}
  \mathcal{L}=\sum_{h=1}^{H}\gamma^{h-1}\,
  \mathbb{E}\bigl[w_{u,t+h}\,\mathrm{CE}\bigl(\pi_\theta(\cdot\mid
  \hat{\mathbf{z}}_{u,t+h}),\,k^\star_{u,t+h}\bigr)\bigr],
  \label{eq:loss}
\end{equation}
a cross-entropy on the target translation $k^\star_{u,t+h}$, discounted by $\gamma\in(0,1)$ over horizons and weighted by what persistence would cost, so that the gradient is dominated by the slots where being wrong is more expensive
rather than by the slots where nothing moved. Gradients from all $H$ terms propagate through the graph, so both units, both encoders and the shared head are optimized jointly. The target $k^\star_{u,t+h}$ is the circular difference between the true peak $b^\star_{u,t+h}$ and the peak of $\mathbf y^{\mathrm{hold}}_{u,t}$, clipped to $[-K_{\max},K_{\max}]$; it is a beam-alignment target rather than a fitted translation of the full profile. The weight is $w_{u,t+h}=\sqrt{1+\Delta^{\mathrm{hold}}_{u,t+h}}$, where
$\Delta^{\mathrm{hold}}_{u,t+h}$ is the regret \eqref{eq:regret} of serving the peak of $\mathbf y^{\mathrm{hold}}_{u,t}$.

The index $h$ counts rollout steps; it equals measurement staleness when
the rollout starts at a fresh measurement.
An imagined step at horizon $h$ is driven by the motion of slot $t+h$ and the belief it produces is consumed at slot $t+h$, by which time that motion has been observed. Deployment therefore runs the same recurrence one step per slot: a user the scheduler skips for eight slots receives eight consecutive applications of
\eqref{eq:prior}, each driven by the position report of the slot it advances
into. Motion is observed at each tracking step; the channel enters only as the target of \eqref{eq:loss}. Future motion is forecast only when compensating the decision delay in Section~\ref{sec:delay}.

\section{Experiments}
\label{sec:exp}
%\fa{the results are strong, maybe  add an ablation on regret weight in the CE loss. One other strong results would be experiments with noisy motion info, if as the motion-position noise increases, and our beam regret  increase, but ideally it  still remain better than persistence over a realistic noise range.}
We build the benchmark from DeepMIMO~\cite{alkhateeb2019deepmimo} v4 ray-traced city
scenarios at $28$\,GHz. Nineteen cities each carry three base stations, so a deployment is a
particular base station in a particular city and the benchmark contains
fifty-seven of them. Splits are whole cities, thirteen for training, three for
validation and three for test, so no map from a test city is used during training and the nine test deployments constitute zero-shot transfer.

Trajectories follow street lines recovered from the receiver grid. Vehicles drive along a street at a varying speed between $15$ to $30$\,m/s and turn is permitted with probability
$0.15$ when they reach one. User-slots with no path are treated as outages. Unless stated otherwise $N=8$ users, a sounding budget of $M=2$ users per slot,
$B=64$ beams and $N_a=64$, $T_s=40$\,ms and episodes are $150$ slots. We assume \(N_{\mathrm{sym}}=1120\) probe-equivalent symbols per \(40\) ms decision slot. Accordingly, one probe consumes \(1/1120\) of the airtime that carries data and two full \(64\)-beam sweeps consume \(11.43\%\). %This normalization is based on the duration of a four-symbol FR2 SS/PBCH block at \(120\) kHz subcarrier spacing. 
We treat each probe unit as orthogonal, user-specific beam-training resource. The reported effective rate gains are conditional on this model. The state width is $d=192$, the profile encoder uses eight patches of eight beams and the head emits $49$ translation classes ($K_{\max}=24$).%this captures almost all learnable shifts.

Training uses AdamW at learning rate $10^{-3}$, weight decay $10^{-4}$,
at most $30$ epochs with early stopping on validation, $H=8$ and $\gamma=0.9$.
Every number
for learned predictors is averaged over ten seeds. The training, validation and test sets contain $156$, $36$ and $36$ episodes.

Measurements are noiseless: a sweep returns the true profile. Current motion features are derived from noiseless position reports supplied at each slot; robustness to measurement and positioning errors is not evaluated here. The belief is trained on beam prediction under round robin measurements and frozen for system evaluation. The scheduling heads are fitted separately on training trajectories with mixed measurement schedules, exposing them to longer gaps than round robin.
\subsection{Beam prediction}
\label{sec:pred}

User motion can make the last measured beam not accurate between measurements.
We first evaluate whether the world model can predict a better serving beam
from the held profile and the intervening motion, without acquiring a new measurement. We compare predictors on the same round robin user-slots, where the most recent measurement is one to three slots old and measure beam regret relative to the best beam in the current channel.

\begin{table}[t]
\caption{Beam regret performance comparison among all methods.}
\label{tab:predict}
\centering
\footnotesize
\begin{tabular}{lrr}
\toprule
predictor & regret (dB) & vs.\ persistence \\
\midrule
perfect CSI & $0.000$ & $+100\%$ \\
translation oracle, $|k|\le24$ & $0.556$ & $+83.5\%$ \\
\textbf{BeamCast (ours)} & $\mathbf{2.742}$ & $\mathbf{+18.9\%}$ \\
BeamCast ablation (no motion) & $3.374$ & $+0.2\%$ \\
persistence & $3.380$ & --- \\
LSTM beam tracking & $3.418$ & $-1.1\%$ \\
geometric shift, closed form & $4.092$ & $-21.1\%$ \\
ridge, matched inputs, no state & $4.597$ & $-36.0\%$ \\
radio map (memorization control) & $18.336$ & $-442.5\%$ \\
\bottomrule
\vspace{-5mm}
\end{tabular}
\end{table}

Table~\ref{tab:predict} reports the comparison on this set. Our model reduces
regret by $18.9\%$ relative to persistence, reaching $2.742$\,dB over the ten training seeds.
The poor cross-city radio-map result motivates holding out entire deployments.
We implement two additional controls. The geometric rule converts the change
in user bearing since the last measurement into a rounded DFT-beam shift,
using position information as in location-aided beam
alignment~\cite{maschietti2017location}; this is our geometric control, rather
than a reproduction of that work's robust alignment algorithm. The second
control uses ridge regression to predict a shift from
the held profile, kinematic features and measurement age. Both lose to
persistence on this benchmark.

The beam-tracking row reproduces the predictor
of~\cite{lim2021tracking} at the published sizes, an LSTM over a three-slot lookback of held
beam directions, inertial signals and user context and an output layer regressing the angular correction to the held direction under a squared-error loss. The reference's uncertainty propagation, sounding-beam optimization and Kalman measurement update require an analytic measurement model, which the ray-traced profiles of this benchmark do not admit.
Its regret is $3.418$\,dB, close to persistence
and not improving on it. The
BeamCast is ahead of the published configuration by $0.676$\,dB on a paired
comparison over seeds.

Withholding motion raises beam regret to $3.374$\,dB, against persistence at $3.380$\,dB and the ablation reaches that value under the same architecture,
optimizer, epoch budget and stopping rule as the full model. The no-motion model performs approximately like persistence. The gap to $2.742$\,dB is related to the motion input rather than to recurrence or capacity.

\begin{table}[tb]
\caption{Beam regret against horizon and the gain over persistence and the
expected calibration error (ECE) of the $H{=}8$ shift distribution.}
\label{tab:horizon}
\centering
\footnotesize
\setlength{\tabcolsep}{3pt}
\begin{tabular}{rrrrrrr}
\toprule
\multirow{2}{*}{$h$} & \multicolumn{3}{c}{beam regret (dB)} & \multicolumn{2}{c}{gain over persistence} & \multirow{2}{*}{ECE} \\
\cmidrule(lr){2-4}\cmidrule(lr){5-6}
& persistence & $H{=}1$ & $H{=}8$ & $H{=}1$ & $H{=}8$ & \\
\midrule
$1$ & $2.066$ & $\mathbf{1.862}$ & $1.893$ & $\mathbf{9.9\%}$ & $8.4\%$ & $0.145$ \\
$2$ & $3.460$ & $\mathbf{2.810}$ & $2.833$ & $\mathbf{18.8\%}$ & $18.1\%$ & $0.161$ \\
$3$ & $4.630$ & $3.511$ & $\mathbf{3.509}$ & $24.2\%$ & $\mathbf{24.2\%}$ & $0.180$ \\
$4$ & $5.567$ & $4.224$ & $\mathbf{4.187}$ & $24.1\%$ & $\mathbf{24.8\%}$ & $0.189$ \\
$5$ & $6.331$ & $4.825$ & $\mathbf{4.658}$ & $23.8\%$ & $\mathbf{26.4\%}$ & $0.201$ \\
$6$ & $6.935$ & $5.508$ & $\mathbf{5.112}$ & $20.6\%$ & $\mathbf{26.3\%}$ & $0.206$ \\
$7$ & $7.598$ & $6.297$ & $\mathbf{5.706}$ & $17.1\%$ & $\mathbf{24.9\%}$ & $0.198$ \\
$8$ & $8.095$ & $6.930$ & $\mathbf{6.138}$ & $14.4\%$ & $\mathbf{24.2\%}$ & $0.200$ \\
\bottomrule
\vspace{-5mm}
\end{tabular}
\end{table}

Skipping measurements can leave a user without a fresh profile for longer
than the gaps encountered in the preceding evaluation. We therefore test
how prediction degrades over successive slots without another measurement,
and whether multi-horizon training improves these longer rollouts in Table~\ref{tab:horizon}. This
training-horizon ablation changes the upper limit $H$ in \eqref{eq:loss}, holding architecture fixed, and evaluates rollouts from a fresh measurement. At $h=1,2$, one-step training is ahead by at most $0.031$\,dB but multi-horizon training helps increasingly at longer gaps. At $h=8$, it achieves $6.138$\,dB versus $6.930$\,dB for one-step training and $8.095$\,dB for persistence: a paired improvement of $0.792$\,dB over one-step training and a $24.2\%$ reduction relative to persistence. The decoder is shared across horizons and receives no horizon argument, isolating the effect of multi-horizon supervision on the evolving belief.

Because the expected-power decoder in \eqref{eq:decode} uses
predicted shift probabilities, we evaluate their calibration. We define the confidence of a prediction as the probability of its most likely translation, and its accuracy as the fraction of slots on which that translation equals the true one. The expected calibration error (ECE) is the mean absolute confidence--accuracy gap. Confidence falls with accuracy as the rollout length increases. The belief is under-confident and the ECE grows from $0.145$ to $0.200$ (Table~\ref{tab:horizon}). A single temperature fitted on the validation cities reduces it to $0.066$ at $h{=}1$ and $0.136$ at $h{=}8$.

\subsection{Selective probing}
\label{sec:probe}
\begin{figure}[t]
\centering
\includegraphics[width=0.85\columnwidth]{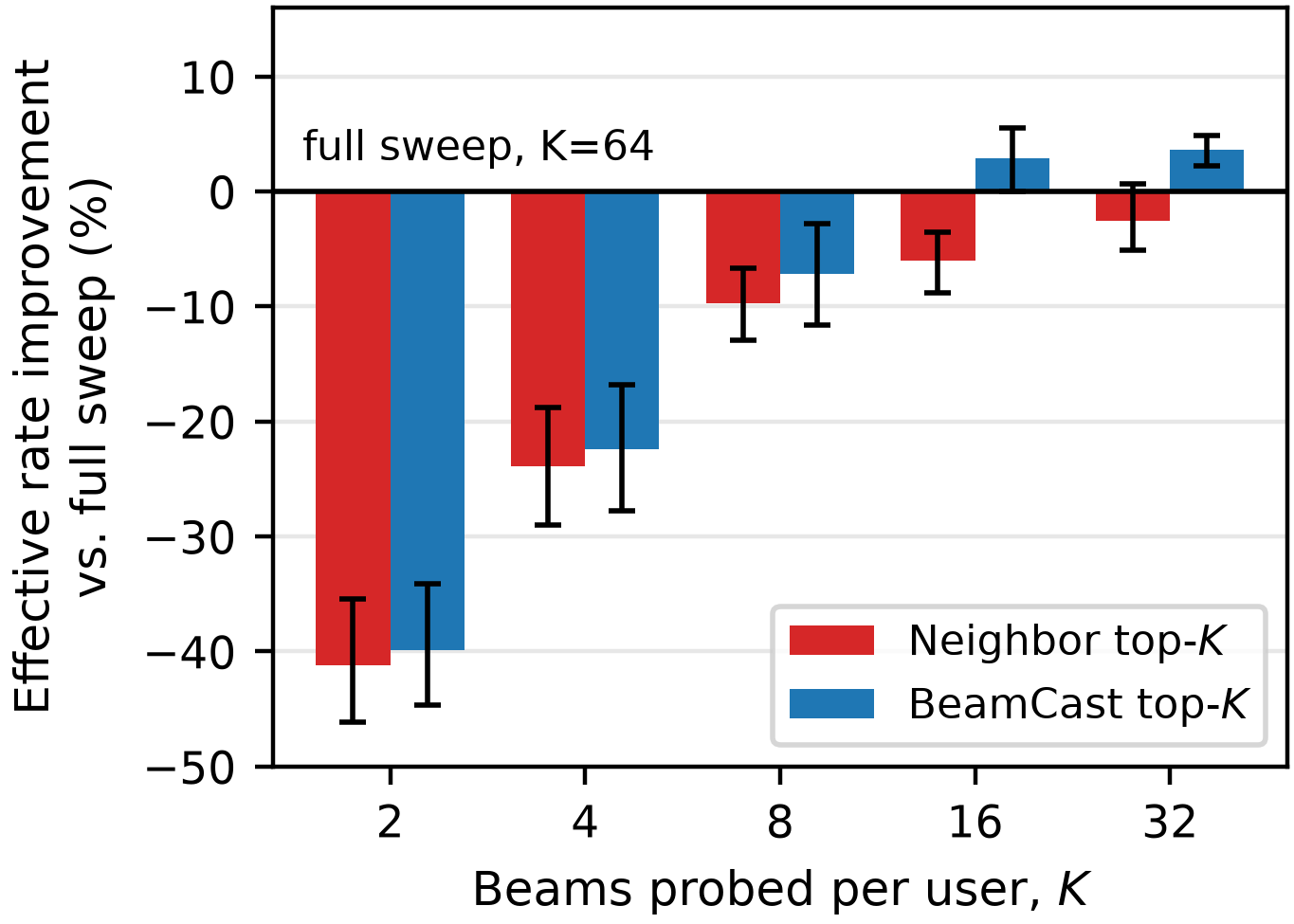}
\caption{Selective probing, as the change in mean effective spectral
efficiency against the full sweep at $K=64$. A budget of $K$ beams costs $2K$ probe symbols per
slot. }
\label{fig:probe}
\vspace{-5mm}
\end{figure}
A full sweep measures all $B$ beams of a sounded user at a cost of $B$ probe symbols, refreshing its channel profile completely. Selective probing measures
only $K$ of them and holds the rest unchanged, trading fresh channel information for data airtime. We evaluate whether selective probing improves effective rate and how much  BeamCast contributes to this improvement. We retain the round robin schedule with $M=2$ users sounded per slot and $B=64$ beams per user, so the measurement cost falls from $128$ to $2K$ probe symbols per slot. Only acquired entries refresh the corresponding values in the held profile and the encoder receives the resulting profile with unmeasured entries left at their previous values; the frozen model continues to predict a complete $B$-beam profile. All arms, including the full-sweep reference, are initialized from a common full-profile measurement in the first slot that is not charged as probing overhead.

Two decisions follow from a reduced probe budget: which beams a sounded user wants to measure
(\emph{candidates}) and which beam carries data to each user (\emph{serving}).
A sounded user is served from its fresh measurement, so serving matters only for the $N-M$ unsounded users. Fig.~\ref{fig:probe}
compares two systems that differ in both decisions at identical cost. The baseline (Neighbor top-$k$) takes the $K$ beams around the peak of the held profile as candidates and serves every user from that same held profile using no model. BeamCast takes the top $K$ entries of the predicted profile as candidates and serves unsounded users from the prediction.

At $K=32$ the measurement overhead is halved and the effective rate exceeds the full-sweep reference by $3.66\%$, reaching $10.133$ bit/s/Hz. Beam regret rises, as it must when fewer beams are observed, but the recovered airtime more than compensates. On the same probe budget, the baseline reaches $9.524$ bit/s/Hz, so BeamCast is what turns a reduced probe budget into a gain rather than a loss: without it, halving the overhead costs rate against full sweeping. The advantage grows as the probe budget tightens until the information loss dominates: BeamCast top-$k$ arm gains $+2.20\%$, $+1.90\%$ and $+2.81\%$ over the baseline at $K=2$, $4$ and $8$, peaking at $+9.41\%$ at $K=16$ and settling at $+6.39\%$ at $K=32$.

The saving has a limit. At $K=16$ the rate remains above the reference, by
$2.86\%$ and below
that probe budget both arms fall behind it: the recovered airtime no longer offsets the loss of fresh channel information. The frozen encoder was trained on complete profiles, so deployment on held profiles of mixed age introduces a distribution shift that may contribute to this degradation; training under
partial observations remains untested.

\subsection{Delayed beam decisions}
\label{sec:delay}

%A beam selected from the predictive model may no longer be suitable when the decision takes effect. We model an end-to-end beam decision delay of $D$ slots between decision and use. The delay models the latency of the control loop that issues the decision including reporting, decision and actuation rather than the beam switch itself, which completes within milliseconds of the activation command. We test whether predicting the beam at the time of use improves serving decisions compared with selecting a beam for the present slot. 

We model a control-loop delay of $D$ slots between beam selection and use, including reporting, decision and actuation. Measurements remain full sweeps under round robin and only serving decisions are delayed. Three arms differ solely in what they commit for slot $t+D$. \emph{Persistence} commits the peak of the last measured profile and has no model at all. \emph{Belief} selects the peak of the predicted profile at slot $t$, without accounting for the delay before transmission. \emph{Rolled} uses constant-velocity extrapolation for the intervening motion and commits the peak of the belief advanced $D$ steps on that prediction. At decision time $t$, position $\mathbf q_{u,t}\in\mathbb R^2$ and velocity $\mathbf v_{u,t}\in\mathbb R^2$ give the causal position forecast:
 $\widehat{\mathbf q}_{u,t+h}
 =\mathbf q_{u,t}+hT_s\mathbf v_{u,t}.
$
Range and bearing are recomputed from each forecast position and supplied to the recurrent transition at that imagined step, while the velocity and acceleration features are held at their launch-slot values. The frozen belief therefore advances through the delay without future  observations or future position reports.
\begin{figure}[t]
\centering
\includegraphics[width=0.85\columnwidth]{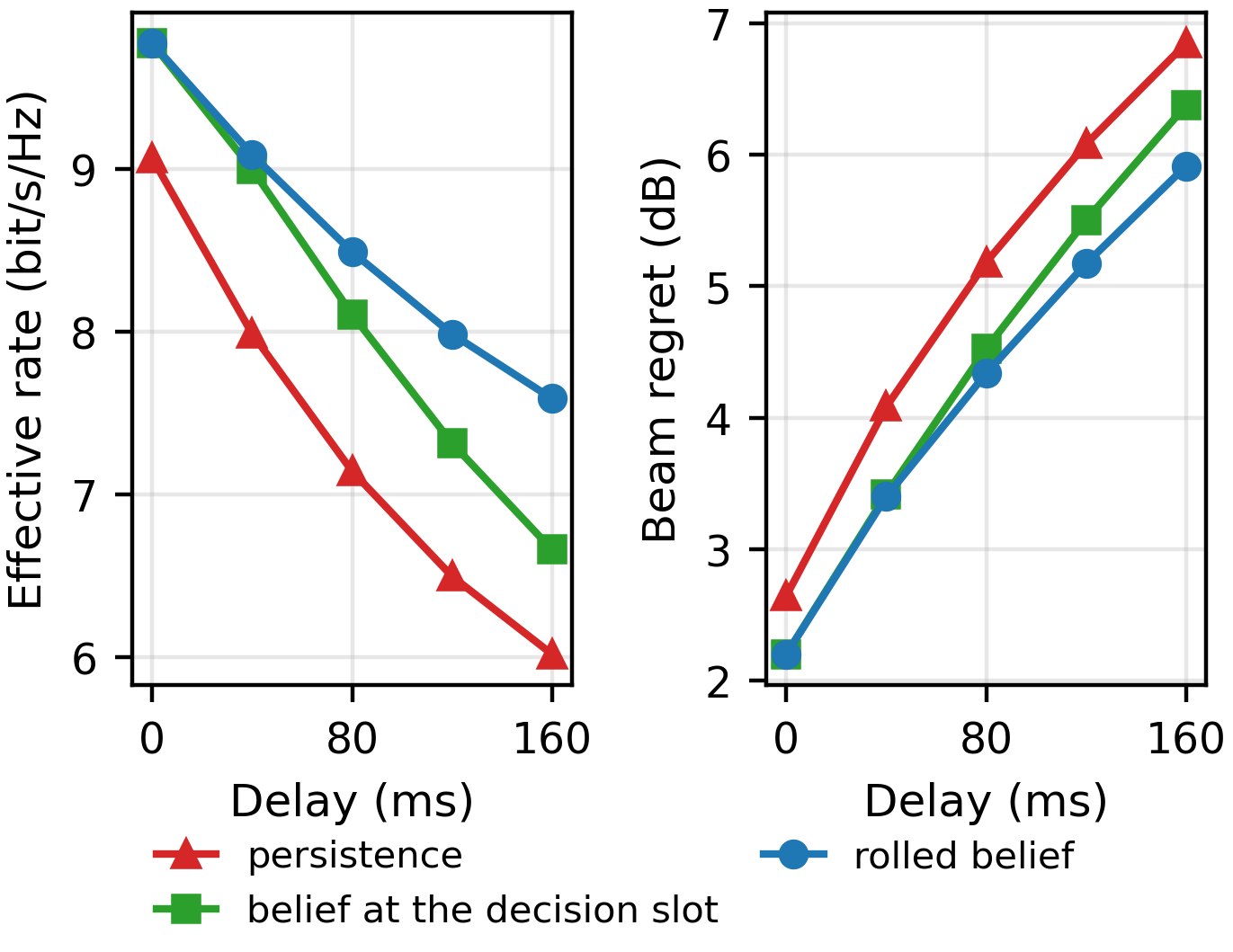}
\caption{Beam decision delay $DT_s$ : mean effective spectral efficiency (left) and mean beam regret (right). \emph{Persistence} uses the peak of the last measured profile, \emph{belief} the peak of the belief at the decision slot and \emph{rolled} the peak of the belief advanced $D$ steps on the causal motion forecast.}
\vspace{-5mm}
\label{fig:switchdelay}
\end{figure}

The two model arms separate as the delay grows (Fig.~\ref{fig:switchdelay}). Without the rollout the belief peaks at $+13.49\%$ over persistence at $80$\,ms and falls back to $+10.67\%$ by $160$\,ms, because a belief aimed at the present slot is nearly as stale as the held profile once four slots have passed. With rollout, the relative gain climbs monotonically to $+26.10\%$ and regret is lower at every nonzero delay.

\subsection{Risk-aware measurement scheduling}
\label{sec:sched}

Round robin measures users on a fixed rotation, although their need for a
fresh measurement can differ in most scenarios.
We examine which users
to measure and whether the entire sounding budget needs to be used. Unlike selective probing, each selected user receives a complete $B$-beam
sweep. The fixed-budget controller always spends the full sounding budget of
$M$ users, while the adaptive
controller may select fewer. Both use the same frozen world model for beam
selection, as does the round robin reference, so the comparison concerns
measurement scheduling.

We prioritize user measurements using predicted beam-error risk.
The score combines the probability that the served beam is wrong with an
estimate of a rate-loss. Both heads read the prior
$\mathbf{z}^-_{u,t}$, since the decision is whether to turn it into a belief and a head reading the belief would already contain the answer. The
score is written as: 
\begin{equation}
S_{u,t}=\widehat{P}_\eta
\bigl(e_{u,t}=1\mid\mathbf z^-_{u,t},\mathbf x_{u,t}\bigr)
\widehat{C}_\eta
\bigl(\mathbf z^-_{u,t},\mathbf x_{u,t}\bigr),
\end{equation}
where $e_{u,t}\in\{0,1\}$ indicates whether the pre-measurement serving beam differs from the optimal beam, and $\eta$ denotes the head parameters. The context $\mathbf x_{u,t}\in\mathbb R^3$
contains estimated SINR, rate and interference from other users' beams, computed from pre-measurement predicted profiles. With the backbone frozen, the probability head is trained by binary cross-entropy and the cost head by regression on error slots ($e_{u,t}=1$). Its target is
$\max (R_u(\mathbf b^\star)-R_u(\tilde{\mathbf b}), 0)$,
where $\mathbf b^\star$ and
$\tilde{\mathbf b}$ collect all users' optimal and selected beams. Here $R_u(\mathbf b)$ evaluates \eqref{eq:rate} using beam vector $\mathbf b$. The target includes interference changes and is not the marginal sum-rate gain from measuring user $u$ alone. %Together they are a hurdle model separating error occurrence from its cost.

\begin{table}[t]
\caption{Risk-aware measurement scheduling under a sounding budget of $M=2$ users per slot. Gain is the mean per-episode rate difference against round robin, with 95\% CI over test episodes.}
\label{tab:sched}
\centering
\footnotesize
\setlength{\tabcolsep}{2pt}
\begin{tabular*}{\columnwidth}{@{}l@{\extracolsep{\fill}}rrrr@{}}
\toprule
policy & rate & probes & gain (\%) & 95\% CI \\
\midrule
round robin & $9.774$ & $128.0$ & --- & --- \\
oldest first & $9.779$ & $128.0$ & $+0.06$ & $[-2.4,+2.2]$ \\
cell context only, no belief & $8.162$ & $128.0$ & $-14.27$ & $[-20.3,-8.2]$ \\
$\widehat{P}(e\mid\mathbf{z})$ alone & $9.837$ & $128.0$ & $+1.92$ & $[-0.8,+4.6]$ \\
$\widehat{P}(e\mid\mathbf{z})\widehat{C}(\mathbf{z})$ & $9.769$ & $128.0$ & $+3.15$ & $[-0.9,+7.1]$ \\
$\mathbf{S}$, fixed top-$2$ & $9.818$ & $128.0$ & $+3.86$ & $[-0.3,+8.0]$ \\
$\mathbf{S}$, adaptive $\lambda=1$ & $\mathbf{9.841}$ & $\mathbf{94.0}$ & $\mathbf{+4.98}$ & $\mathbf{[+0.8,+9.2]}$ \\
\midrule
WM-MPC planner & $8.712$ & $128.0$ & $-8.68$ & $[-15.6,-2.1]$ \\
\midrule
oracle: true rate gain & $10.793$ & $128.0$ & $+12.87$ & $[+8.6,+17.1]$ \\
\bottomrule
\end{tabular*}
\vspace{-3mm}
\end{table}

Episode rates span $0.56$ to $29.20$ bit/s/Hz on this benchmark, so we compare policies by the mean of per-episode relative rate differences against round robin and report its paired 95\% confidence interval. Table~\ref{tab:sched} shows that among the fixed-budget learned policies, ranking on beam-error probability alone
gains $1.92\%$ over round robin, adding the cost estimate gives
$3.15\%$ and supplying cell-level context on top of both gives $3.86\%$. 
Dropping the belief and keeping only the cell context loses $14.27\%$ indicating that the cell-level features alone do not
provide a useful scheduling signal. A privileged-information reference on the
true rate gain reaches $12.87\%$. The fixed-budget policies do not show a statistically conclusive improvement
over round robin. The adaptive controller ranks users by $S_{u,t}$ and
chooses $k\in\{0,\ldots,M\}$ to maximize
$(1-\lambda kB/N_{\mathrm{sym}})(\widehat R_{\mathrm{sum}}+\sum_{i=1}^{k}S_{(i),t})$,
where $S_{(i),t}$ is the $i$th largest score and $\widehat R_{\mathrm{sum}}$
is the predicted pre-measurement sum rate. With the nominal airtime charge
$\lambda=1$, it uses $94.0$ probes instead of $128$ ($26.5\%$ fewer) and
improves effective rate by $4.98\%$ over round robin, including the airtime
saving. Against fixed top-$2$, which uses the identical score and belief
but always probes two users, it gains $1.18\%$. WM-MPC, which prices measurements through belief rollouts, underperforms round robin ($8.712$ versus $9.774$ bit/s/Hz) at the same $128$ probes.
This is consistent with the decoder's limited representation of power
evolution: it predicts beam displacement while retaining held-profile
power levels, restricting its usefulness for rate-based planning.

\section{Conclusion}
We proposed BeamCast to balance beam accuracy and measurement overhead in mmWave networks. By decoupling the predictive learning of the radio environment from control tasks, we demonstrated that a motion-conditioned belief state can effectively guide selective beam probing, mitigate decision latency and prioritize user sounding. Our results show that predicting beam profile shifts under partial observation reduces beam regret by 18.9\% compared to persistence. Compared with round robin scheduling, the adaptive policy reduces probe overhead by 26.5\% and improves effective rate by 4.98\% on average
across test episodes. We performed a zero-shot evaluation on unseen held-out cities to test model capability to capture the underlying mechanics of user motion and beam evolution rather than memorizing specific geographic layouts. 
\bibliographystyle{IEEEtran}
\bibliography{ref}

\end{document}